\documentclass[%
reprint,
superscriptaddress,
bibnotes,
footinbib,
amsmath,
amssymb,
aps,
pra,
floatfix,
]{revtex4-2}

\usepackage{graphicx}
\usepackage{dcolumn}
\usepackage{mathrsfs}
\usepackage{bm}
\usepackage{bbm}
\usepackage{braket}
\usepackage{comment}
\usepackage[dvipsnames]{xcolor}
\usepackage{hyperref}
\usepackage{graphicx}
\usepackage{svg}
\usepackage[caption=false]{subfig}
\usepackage{float}
\usepackage[export]{adjustbox}

\definecolor{darkblue}{rgb}{0.,0.,0.6}
\definecolor{darkgreen}{rgb}{0.,0.6,0.0}
\definecolor{darkorange}{rgb}{0.8,0.4,0.2}

\newcommand{\TEMz}{${\rm TEM_{00}}$\,}
\newcommand{\TEMu}{${\rm TEM_{01}}$\,}

\newcommand{\Rice}{\affiliation{Department of Physics and Astronomy, Rice University, Houston, TX 77005, USA}}
\newcommand{\APP}{\affiliation{Applied Physics Graduate Program, Smalley-Curl Institute, Rice University, Houston, TX 77005, USA }}

\begin{document}
\preprint{APS/123-QED}

\title{High-Efficiency Beam Arrays with Simultaneous Phase and Amplitude Control for Qubit Manipulation}%

\author{Midhuna Duraisamy Suganthi}
\email{md76@rice.edu}
\Rice
\APP
\author{George Tomaras}
\Rice
\APP
\author{Abhishek Menon}
\Rice
\author{April Sheffield}
\altaffiliation{Present address: National Institute of Standards and Technology, Boulder, Colorado 80305, USA}
\Rice
\author{Rayan Wehbe}
\Rice
\author{Visal So}
\altaffiliation{Present address: California Institute of Technology, Pasadena, California 91125, USA}
\Rice
\author{Roman Zhuravel}
\Rice
\author{Guido Pagano}
\email{pagano@rice.edu}
\Rice

\begin{abstract}

Site-selective manipulation of trapped-ion and neutral-atom arrays often requires independent control of the amplitude and phase of the optical driving field at each qubit. Existing methods for generating such complex beam arrays generally sacrifice optical efficiency or spatial resolution, impose constraints on array geometry, or require multiple optoelectronic devices. Here, we experimentally demonstrate a high-efficiency, reconfigurable optical system operating at UV wavelengths that uses a single phase-only spatial light modulator (SLM) to generate one- and two-dimensional arrays with over a thousand focused beams, each with independently programmable amplitude and phase. We introduce a quadratic phase profile into the computational target and optically compensate for it through controlled Fresnel propagation. For representative arrays, this approach increases diffraction efficiency up to tenfold over corresponding conventional Fourier-plane implementations, while achieving a predicted complex-field fidelity $\gtrsim99\%$ for most array configurations. This method is applicable to optical-tweezer and trapped-ion platforms and provides a route toward qubit manipulation, programmable couplings to internal and motional degrees of freedom, including the engineering of spatially structured entangling interactions.
\end{abstract}
\maketitle


\emph{Introduction} - 
Trapped ions and neutral atoms are among the leading platforms for quantum computation and simulation, and in most architectures, much of the programmability derives from the ability to coherently address individual qubits with laser beams \cite{Pino2021, Bluvstein2024, Ransford2026, Bluvstein2026}.  
Beyond controlling the positions and intensities of the addressing beams, engineering their spatial complex fields enables new forms of atomic control. For example, structured optical fields have been used to realize three-dimensional trapping geometries for individual atoms \cite{Li2012Bottle, Barredo2020Bottle} and to coherently prepare motional angular-momentum states in optical tweezers \cite{Lunt2024engineering, Lunt2024realization}. The spatial phase of the optical field can serve as an additional degree of freedom for engineering local light-matter interactions. In trapped-ion systems, structured light carrying orbital angular momentum \cite{Schmiegelow2012, Schmiegelow2016, Stopp2022} and engineered optical-field gradients \cite{Cui2025, Mai2025, faorlin2026entanglingionsengineeredlight} provide new mechanisms for addressing electronic transitions, coupling internal and motional degrees of freedom, and implementing entangling gates. 

\begin{figure*}[t!]
    \centering
    \includegraphics[width=0.95\textwidth]{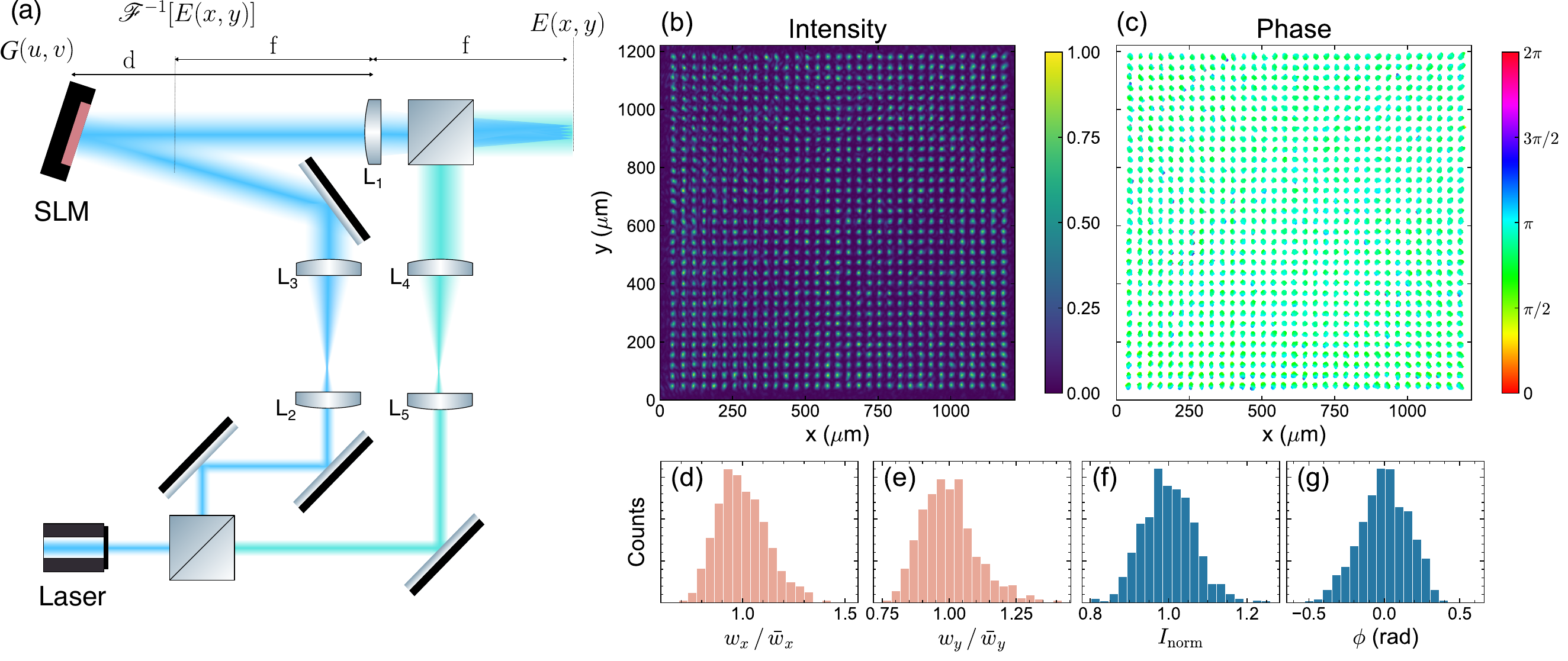}
    \caption{(a) Optical setup for beam characterization. $L_1$ is the Fourier lens whose focal length is $f=200$ mm in our setup. $L_2$ and $L_3$ have focal length of $100$ mm and $500$ mm respectively for beam expansion in the SLM path (blue). $L_4$ and $L_5$ constitute the set of effective lenses to expand the reference beam (green) to $4.5$ mm waist. (b) Intensity profile and (c) extracted phase profile of experimental $33\times33$ beam array. (d-e) Histograms  of the horizontal and vertical waists $(w_x,w_y)$ with a relative standard deviation for $\sigma_{w_x}/\bar{w}_x=0.12$ and $\sigma_{w_y}/\bar{w}_y=0.1$, respectively. (f-g) Histograms of the normalized intensity and phase, with a relative standard deviation of $\sigma_I/\bar{I}=0.061$ and $0.165/ (2\pi)$, respectively. 
    }
    \label{fig_Optical_setup_33by33}
\end{figure*}

Established optical-addressing technologies often involve trade-offs among the spatial reconfigurability, temporal control, and independent programmability of individual beams in large arrays. Multichannel acousto-optic modulators \cite{Debnath2016, Egan2021} and integrated photonic or optomechanical platforms \cite{zhao2025, Sotirova2024} provide fast per-channel control over optical amplitude, frequency, and phase, but the beam positions are fixed by the hardware in a predetermined layout. Acousto-optic deflectors (AODs) allow dynamic beam repositioning, but typically of a small number of beams at a time \cite{Pogorelov2021, Chen2024Forte}, whereas MEMS-based beam-steering systems provide dynamic addressing but typically redirect a limited number of beams \cite{Wang2020}. 
Metasurfaces and metalenses provide compact, passive platforms for generating and focusing optical tweezers for single-atom trapping \cite{Hsu2022, Huang2024, Holman2026}. However, their optical functions are generally fixed after fabrication, limiting real-time reconfigurability. Holographic beam shaping with a spatial light modulator (SLM), by contrast, enables the generation of large, reconfigurable beam arrays with programmable positions, spacings, and spatial-mode profiles from a single device, while also allowing in-situ correction of optical aberrations \cite{Zupancic2016, Shih2021, Bowman2017, Nogrette2014, knottnerus2025}. Nevertheless, the accuracy of the amplitude and phase at the image plane, the diffraction efficiency, and the crosstalk depend on both the algorithm used to generate the hologram and the optical configuration. In particular, the low diffraction efficiency of many existing methods for generating beam arrays with independently programmable amplitude and phase poses a significant limitation in the field of atom-based quantum technologies as these systems scale to increasing numbers of qubits \cite{Ransford2026, Bluvstein2026}.

Since phase-only SLMs cannot directly modulate the local optical amplitude of the incident optical field, generating a prescribed complex field requires encoding both amplitude and phase information into a single phase pattern. Direct encoding methods achieve this using spatial carrier gratings and Fourier-plane filtering \cite{Bagnoud2004, Davis2021}. Related approaches employ superpixel constructions based on binary digital micromirror devices \cite{Goorden2014}, generally at the expense of optical efficiency or effective spatial resolution. Alternatively, iterative hologram-design algorithms determine the phase pattern through repeated numerical propagation and constraint enforcement. These include Gerchberg–Saxton algorithms with amplitude and phase constraints imposed either within a selected region \cite{Yuan_2014} or across the entire image plane \cite{Wu2015}. Phase and amplitude control can be achieved via direct optimization of a complex-field cost function using conjugate-gradient descent in a constrained region, although this can result in an optical efficiency-fidelity trade-off \cite{Bowman2017}. 

Cascaded phase-only modulators provide an alternative route to independent amplitude and phase control \cite{Jesacher2008, Zhu2014, Hu23}, but require a more complex optical setup for accurate registration of the two modulation planes \cite{Zhu2014, Ma2024}. 

In this work, we demonstrate a high-fidelity, high-efficiency method for generating optical beam arrays with independently programmable amplitude and phase using a single phase-only SLM. We compute the SLM phase pattern through gradient-based optimization with backpropagation, minimizing a composite loss function that accounts for complex-field overlap~\cite{Bowman2017}, beam-to-beam uniformity, and diffraction efficiency. We introduce an additional quadratic phase profile into the target field, which broadens the intensity distribution of the back-propagated target at the SLM plane, thereby increasing diffraction efficiency \cite{Shimobaba2015, Pang2017, Shih2021, Zhou2024}. We compensate for the added quadratic phase by adjusting the SLM-to-lens separation, exploiting Fresnel propagation to recover the desired complex field at the output plane while retaining the efficiency improvement.

\emph{Increased Efficiency with Target Curvature} - For a phase-only hologram, the diffraction efficiency is bounded by the amplitude overlap between the illumination field and the field that the target requires in the SLM plane \cite{Wyrowski:91, Verhoeven:16}. 

For Gaussian incident illumination, the maximum achievable efficiency can be written as \cite{Zhou2000, Verhoeven:16}:
\begin{equation}
    \eta_{\rm max}=  \frac{\left( \int |G(u,v)| |F(u,v)| du dv \right)^2}{\int |G(u,v)|^2 du dv \int |F(u,v)|^2 du dv},
\end{equation}
where $(u,v)$ are the spatial coordinates in the SLM plane, $G(u,v)$ is the complex amplitude of illumination, which includes the Gaussian intensity $|G(u,v)|$ and $\varphi(u,v)$, the phase mask imprinted by the SLM. $F(u,v)=\mathscr{F}^{-1}[E(x,y)]$ is the inverse Fourier transform of the target complex electric field in the image plane $E(x,y)$ with spatial coordinates $(x,y)$.
However, for a finite-input-size beam, it is not possible to achieve this maximum efficiency without introducing noise in the region of interest, thereby degrading the accuracy of the resulting light pattern.

\begin{figure*}[t!]
    \centering
    \includegraphics[width=1\linewidth]{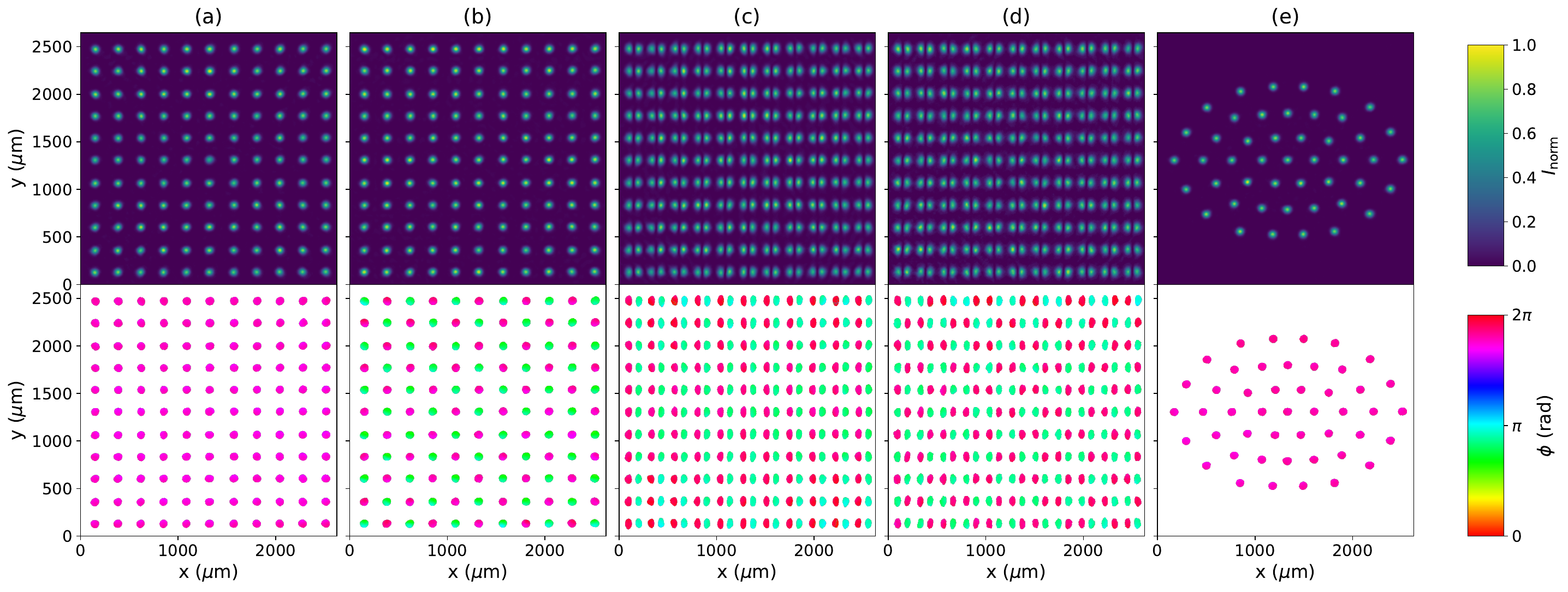}
    \caption{Experimental results acquired in the setup shown in Fig. \ref{fig_test_setup} (see Supplementary Materials) with curvature $\alpha_c = 0.75$ to generate a $11 \times 11$ array with (a) Uniform phase \TEMz (b) Alternating phase \TEMz (c) Uniform phase \TEMu (d) Alternating phase \TEMu and (e) Uniform phase \TEMz on positions of a 2D 47-ion crystal.}
    \label{fig_2Dimages}
\end{figure*}

When addressing individual qubits, the target field $E(x,y)$ often consists of beam arrays with prescribed structured phase patterns, whose Fourier transform $F(u,v)$ can exhibit sharp peaks, resulting in poor amplitude overlap with the smooth Gaussian illumination at the SLM plane.
In holographic displays, a related challenge arising from speckle noise induced by random-phase initialization has been addressed by superimposing a quadratic phase profile on the target image, which is equivalent to illuminating the object with a virtual diverging point source. This approach redistributes the Fourier-plane amplitude distribution at the SLM plane and has been incorporated into both non-iterative \cite{Shimobaba2015, Pang2017} and iterative \cite{Shen2021, Zhou2024} hologram-generation methods to achieve high image quality and diffraction efficiency. 
Crucially, however, in display applications only the reconstructed intensity matters, so the quadratic phase can be tolerated at the image. In contrast, coherent qubit control requires precise control of the optical phase at each qubit site, and an uncompensated quadratic phase curvature would introduce position-dependent phase errors across the array.

Here, the additional quadratic phase curvature is removed optically by placing the Fourier lens of back focal length $f$ at a distance $d\neq f$ from the SLM (see Fig.~\ref{fig_Optical_setup_33by33}a). For an input field $G(u,v)$ at the SLM plane, located a distance $d$ from a thin lens of focal length $f$, the resulting electric field $E(x,y)$ at the image plane is given by \cite{Goodman2005}
\begin{eqnarray}  
    E(x,y) &= & \frac{1}{i\lambda f} \exp\left[i\frac{k}{2f}\left(1-\frac{d}{f}\right)\left(x^2+y^2\right)\right] \times \nonumber\\
    &  &\int G(u,v)\exp\left[-i\frac{2\pi}{\lambda f}(x u + y v)\right] du \,dv,
    \label{eq_prop}
\end{eqnarray}
where the quadratic phase prefactor accounts for free-space Fresnel propagation over a distance $d$ before the lens. In the optimization routine, by using a quadratically chirped target image of complex amplitude $E_\alpha(x,y)=\exp[{-i \alpha (x^2 + y^2)}]E_t(x,y)$ with curvature
\begin{equation}
  \alpha= \frac{\pi}{\lambda}\left(\frac{f-d}{f^2}\right),
\label{eq_alpha}
\end{equation}
the Fresnel propagation exactly matches the design curvature and de-curves the optical wavefront, providing the desired complex amplitude $E_t(x,y)$ with increased efficiency at the image plane.

\begin{table}[t!]
\caption{Summary of experimental and theoretical diffraction efficiencies ($\eta$), fidelities ($F$), and non-uniformities $I_\text{nu}$, $\phi_\text{nu}$ (in units of radians) for representative beam-array patterns.}
\label{tab:expt}
\footnotesize
\centering
\begin{tabular}{|l@{\,}l|c|c|c|c|c|c|c|c|}
\hline
\multicolumn{2}{|c|}{}
& \multicolumn{4}{c|}{\textbf{Experiment}}
& \multicolumn{4}{c|}{\textbf{Theory}} \\
\hline
\multicolumn{2}{|c|}{\textbf{Target}}
& \textbf{$\eta$} & \textbf{$\mathcal{F}$} & \textbf{$I_\text{nu}$} & \textbf{$\phi_\text{nu}$}
& \textbf{$\eta$} & \textbf{$\mathcal{F}$} & \textbf{$I_\text{nu}$} & \textbf{$\phi_\text{nu}$} \\
\hline
& Fig.~\ref{fig_2Dimages}(a)
& 0.193 & 0.983 & 0.072 & 0.08 &0.21 & 0.9998 & 0.0067 & 0.0059\\
\hline
& Fig.~\ref{fig_2Dimages}(b)
& 0.196 & 0.960 & 0.057 & 0.18 &0.21 & 0.9998 & 0.0065 &  0.0059\\
\hline
& Fig.~\ref{fig_2Dimages}(c)
& 0.135 & 0.962 & 0.087 & 0.16 &0.156 & 0.9998 & 0.0025 & 0.020\\
\hline
& Fig.~\ref{fig_2Dimages}(d)
& 0.132 & 0.904 & 0.077 & 0.24 &0.143 & 0.9998 & 0.0029 & 0.018\\
\hline
& Fig.~\ref{fig_2Dimages}(e)
& 0.174 & 0.953 & 0.168 & 0.07 &0.19 & 0.9999 & 0.0661 & 0.098 \\
\hline
& Fig.~\ref{fig_1DTEM}
& 0.115 & 0.973 & 0.027 & 0.09 &0.13 & 0.9999 & 0.044 & 0.0026\\
\hline
\end{tabular}
\vspace{-0.5cm}
\end{table}

\emph{Experimental Setup and Results} - The LCOS-SLM used in the setup is Hamamatsu X15213. It consists of an array of $1272 \times 1024$ pixels, each 12.5 $\mu m$ wide. Our setup involves a 411 nm laser beam split into a reference beam and the SLM beam using a non-polarizing beam splitter. The SLM beam is expanded to a beam waist of 3 mm and is incident on the SLM at an angle of less than 5 degrees. The reflected beam from the SLM is focused on the camera using a 200 mm lens. The SLM-to-lens separation is set to $d=850$ mm, maximizing the amplitude overlap between the incident Gaussian illumination and the back-propagated target field for a uniform $11\times11$ beam array. 

We define the curvature $\alpha_c$ as a dimensionless parameter representing the scaled quadratic phase curvature applied to the SLM phase pattern. It is related to the curvature parameter $\alpha$ defined in Eq.~\eqref{eq_alpha} by
\begin{equation}
    \alpha=\alpha_c\frac{\pi}{N_p} \left[{\frac{N_p p_x}{\lambda f}}\right]^2.
\end{equation}
Here, $p_x$ is the physical SLM pixel size, and $N_p$ is the number of SLM pixels along an axis used in the computation. To increase the numerical sampling resolution in the image plane, we zero-pad the SLM array by a factor of two before propagation, bringing the effective number of pixels to $N_p=(1272\times2)$ along the horizontal axis and $N_p=(1024\times2)$ along the vertical axis.

\begin{figure}[thbp]
    \centering
    \includegraphics[width=0.9\linewidth]{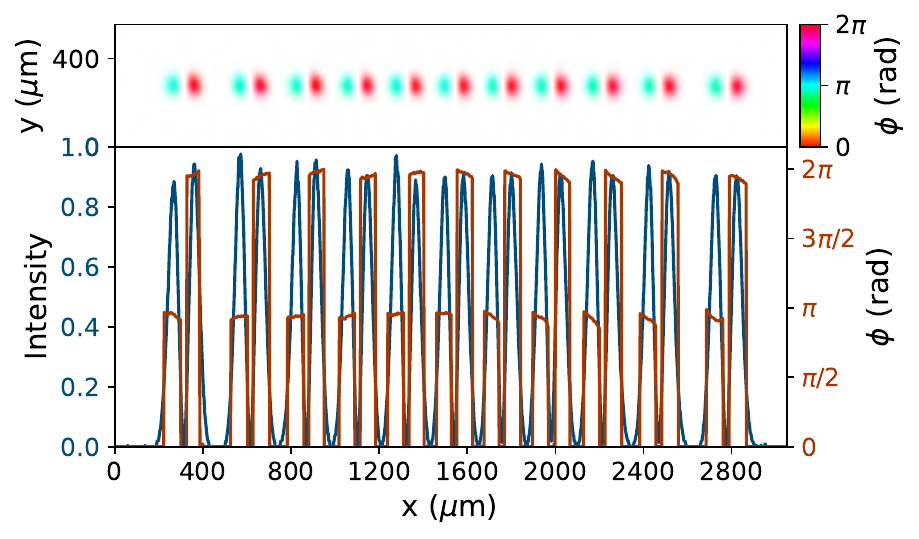}
    \caption{Beam array of 11 \TEMu with spatial positions matching the equilibrium positions of ions subjected to harmonic confinement. The top panel displays the measured intensity and retrieved phase, encoded in the brightness and color scale, respectively. The bottom panel shows one-dimensional profiles of the measured intensity and phase across the beam array.}
    \label{fig_1DTEM}
\end{figure}

To characterize the amplitude $A(x,y)$ and phase $\phi(x,y)$ of the electric field $E(x,y)=A(x,y)\exp[i\phi(x,y)]$ at the image plane, we directly measure the intensity of the SLM-generated field using a CMOS camera (Blackfly S BFS-PGE-120S4M, 1.85 $\mu$m pixel size). We retrieve the phase by using a Mach-Zehnder interferometer of the field with a reference beam of 4.5 mm waist, which provides an approximately uniform reference phase across the structured-light pattern. Using a three-step phase-retrieval interferometric method \cite{Zupancic2016}, we record the interference patterns at relative phase offsets of $0$, $\pi/3$, and $2\pi/3$ to reconstruct the spatial phase distribution $\phi(x,y)$. We then fine-tune the value of $\alpha_c$ in the simulation to match the experimentally observed curvature.
We measure the experimental efficiency by comparing the diffracted power of the target phase pattern with the case of a pure grating pattern to separate the zero- and first-order, which has 80\% efficiency. The diffracted power is measured with a power meter placed in front of the camera, using an iris to avoid counting the power contribution from the noise outside the region of interest.
\begin{figure}[htbp]
    \centering
    \includegraphics[width=0.95\columnwidth,trim={0.3cm 0 0 0}, clip]{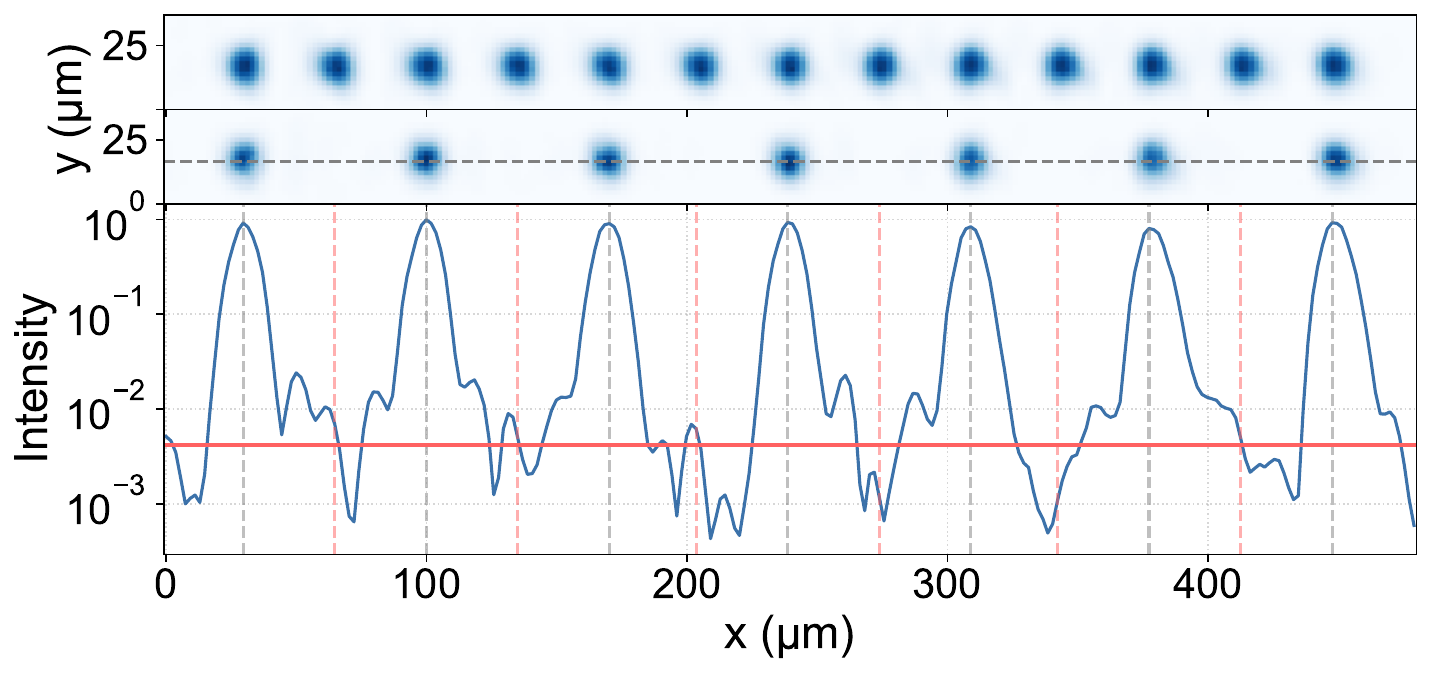}
    \caption{Measured intensity profile of a 13-site uniform-phase beam array with every other beam switched off, showing an average intensity crosstalk of $4.1\times 10^{-3}$ (solid red line) at the missing switched-off beam locations (dashed red line). The spacing between beams is 3.7 waist radii. Given the limited dynamic range of the camera sensor, we used a linear interpolation across different exposure times to span the three orders of magnitude in intensity.}
    \label{fig_crosstalk}
\end{figure}

The optical setup is shown in Fig. \ref{fig_Optical_setup_33by33}(a), while the measured intensity and retrieved phase profiles of a $33\times33$ beam array are presented in Figs. \ref{fig_Optical_setup_33by33}(b) and (c), respectively.
The efficiency of the $33\times33$ array is around $6\%$ at fidelity of 0.999 for the curvature of the setup at $\alpha_c=0.675$. Efficiency is not at its maximum, as the setup is optimized for the optimal curvature for smaller arrays, and this curvature is above the optimal for this beam array size (see supplementary material).
We also report experimental results for representative two-dimensional beam arrays (Fig.~\ref{fig_2Dimages}) and a one-dimensional TEM$_{01}$ beam array with spacing matching an ion chain subjected to harmonic confinement (Fig.~\ref{fig_1DTEM}). The corresponding experimental and theoretical performance metrics are summarized in Table~\ref{tab:expt}.

Optical imperfections can introduce wavefront aberrations and local phase gradients across the beam array, as well as non-uniformities in beam intensities. We apply aberration correction using the interfering-patch method \cite{Zupancic2016}, in which light diffracted from a fixed reference region near the center of the SLM interferes with light diffracted from successive regions across the SLM aperture. The resulting interference pattern enables a precise mapping of the aberrations induced by both the optical setup and the SLM itself.

To correct for variations in peak intensity, we implement an iterative feedback procedure in which the target peak intensities supplied to the gradient-descent algorithm are adjusted inversely to the measured deviations until the desired uniformity is achieved. 

For large-field arrays, small residual aberrations in the beams are observed away from the center, causing waist deviations to occur predominantly in the outer regions of the field of view.
For example, as shown in Fig. \ref{fig_Optical_setup_33by33}, we characterize the relative variations in beam waist across the array, which are on the order of 10\% for the $33 \times 33$ beam array. We also attribute these deviations to our use of the direct laser diode output due to power constraints. The elliptical shape and the departure from a Gaussian wavefront are not entirely compensated by the aberration correction, which causes the relative waist standard deviation to be larger than the predicted 0.8\%.

As for phase errors induced by aberrations, we note that, although Eq. \eqref{eq_prop} is strictly valid only in the thin-lens approximation, ray-optics simulation of our optical setup with thick lenses shows that the residual aberrations are not generated by the curvature method itself, as the wavefront error is calculated to be below $0.1\,\lambda$ across the whole field of view. 

Additionally, we characterize the setup's crosstalk using a $1\times13$ uniform-phase Gaussian beam array by switching off every other beam. We find that at the off-beam positions, the average experimental crosstalk due to adjacent beams is about $4.1\times 10^{-3}$ in intensity (see Fig. \ref{fig_crosstalk}).


\emph{Algorithm} - 
To compute the target field $E_t(x,y)$, we use a gradient-descent algorithm with backpropagation to determine the SLM phase pattern that yields the desired complex target field. The optimization is run until the simulation fidelity reaches 0.9998 or converges, whichever occurs first. The optimizations are implemented in PyTorch (v2.12) with CUDA 13.6 and executed on an NVIDIA GeForce RTX 5080 GPU. The loss parameter is taken as the deviation of the complex overlap between the desired and calculated electric fields from unity. The loss function is given by
\begin{equation}
    l_{o} = 1- \frac{  |\langle E^*_t E_c \rangle|^2 }{||E_t||^2 ||E_c||^2 + \epsilon},
\end{equation}
where $E_t$ and $E_c$ are the target and calculated electric fields at the image plane, respectively. We also define the complex overlap and norm of the fields as $\langle E^*_t E_c\rangle=\int E_t^*(x,y) E_c(x,y) dx dy$ and $||E||^2=\int |E(x,y)|^2 dx dy$. A small quantity $\epsilon \approx 10^{-12}$ is added to stabilize the loss function in regions of low intensity of the target field. This metric is directly related to the fidelity defined as
${\mathcal{F}}= {  |\langle E^*_t E_c \rangle|^2 }/{(||E_t||^2 ||E_c||^2)}$ inside the region of interest. Here, $E_t$ and $E_c$ are normalized to only the region of interest defined by a fixed circle around each ion position.

\begin{figure}[t!]
    \centering
    \includegraphics[width=0.95\columnwidth,trim={0.2cm 0 0 0}, clip]{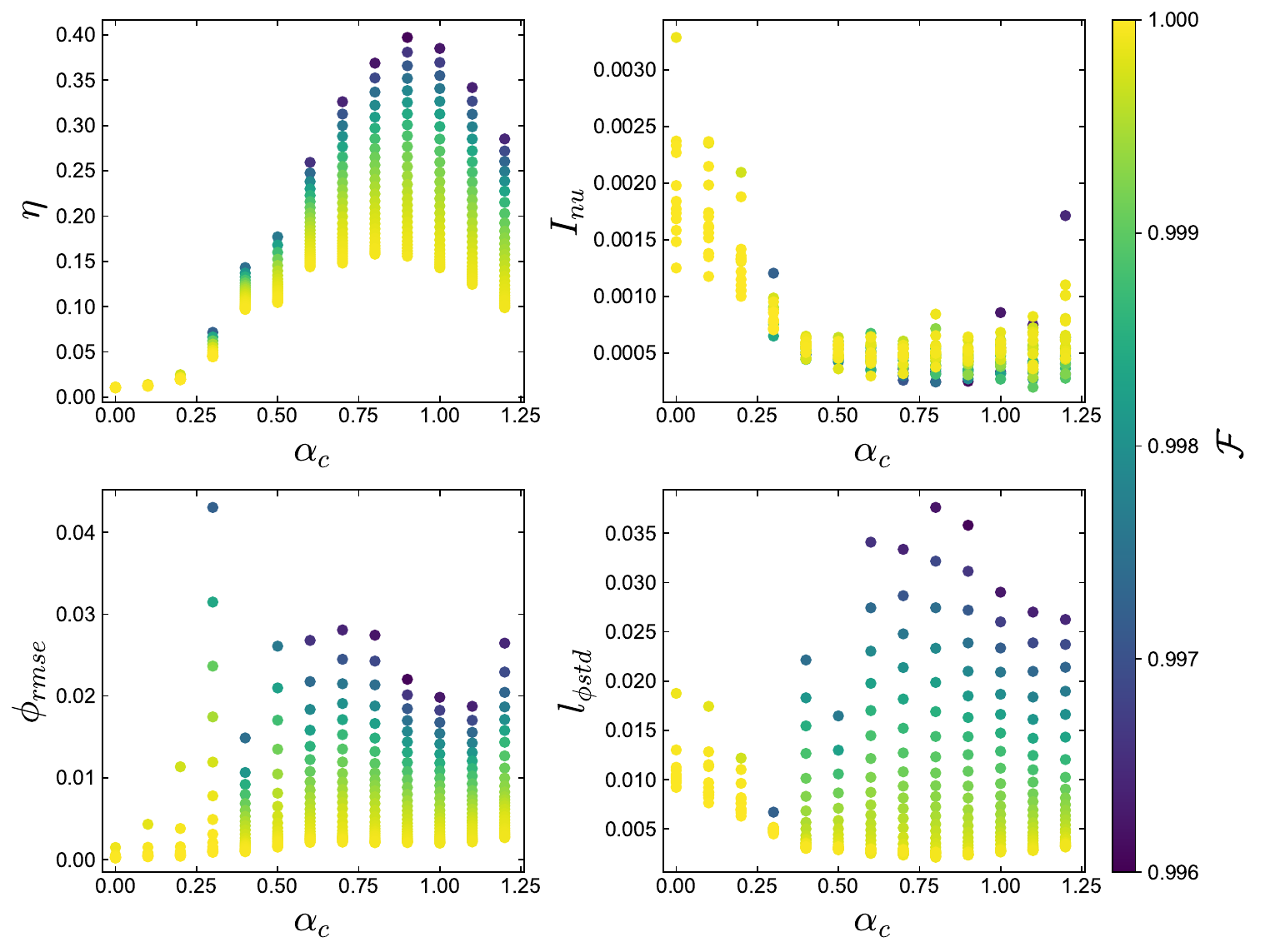}
    \caption{Diffraction efficiency and beam non-uniformity as functions of quadratic phase curvature and fidelity for a 11$\times$11 uniform phase beam array.}
    \label{fig:eff_vs_fid}
\end{figure}

We focus primarily on uniform-amplitude beam arrays, which are relevant to applications in quantum computing and simulation. To ensure uniformity in both the intensity and phase, we add specific metrics that depend on the intensity and phase to the loss function. For intensity non-uniformity, we use
root-mean-square error (RMSE) defined as:
\begin{equation}
    {I_\text{nu}}= \sqrt {\frac{1}{N}\sum_{i=1}^N |{\langle |A_{t}|^2 \rangle_i} - {\langle |A_{c}| ^2\rangle_i} |^2}.
\end{equation}

where $A_t(x,y)$ and $A_c(x,y)$ are the target and calculated amplitudes in the image plane, respectively. Here, $\langle A \rangle_i$ refers to the weighted average of the beam amplitude over the four closest pixels to the location of the $i$-th beam, normalized by the mean of the amplitudes of the beams, with the sum running over $N$ beams. Similarly, for the phase non-uniformity, we use

\begin{eqnarray}
    {l_{\phi\text{nu}}} &=& \sqrt{\frac{2}{N}\sum_{i=1}^N [1-\cos(\langle \phi_{t} \rangle_i - \langle \phi_{C} \rangle_i )]},\\
    {l_{\phi \text{std}}}&=& \frac{1}{N}\sum_{i=1}^N  \sigma[{\phi_C}]_i.
\end{eqnarray}
Here, $\phi_t(x,y)$ and $\phi_c(x,y)$ are the target and the calculated phases in the image plane, respectively, and $\sigma[{\phi_C}]_i$ is the standard deviation of the local phase calculated around a fixed area of $5\times5$ pixels at each beam position. These metrics enable us to ensure a flat and uniform phase within each beam.
As we will explain in the following (also see Fig. \ref{fig:eff_vs_fid}), there is a tradeoff between fidelity and efficiency that is more pronounced when using the target with a non-zero quadratic curvature $E_{\alpha}$. In cases where high efficiency is needed, we add a metric
\begin{equation}
    {l_{\eta}}= \mathrm{Max}[0,\eta_{target}-\eta_c],
\end{equation}
which is dependent on the calculated efficiency, thereby bounding the fidelity. Here, $\eta_{target}$ and $\eta_c$ are the target and calculated efficiency at each step of the algorithm. Therefore, the generalized weighted loss function is given as
\begin{equation}
    L_{\text{total}}=(1-\alpha-\beta-\gamma-\delta)l_{o} +\alpha I_\text{nu}+\beta l_{\eta}+\gamma l_{\phi \text{nu}} +\delta l_{\phi \text{std}},
    \label{eq_loss}
\end{equation}
whose weights are chosen to ensure that the overall scales of the losses are comparable with each other.
In the simulations shown in Fig.~\ref{fig:eff_vs_fid}, the loss function is initially set to $l_{o}$ until it falls below a target threshold, after which the remaining weighted terms are added to $L_{\text{\text{total}}}$ to reduce phase and intensity non-uniformity. The time taken for each iteration depends on the complexity of the loss function, and the steps taken for convergence depend on the initial phase and rate of gradient descent.

\emph{Efficiency vs Fidelity} - As established in the literature, there is a clear trade-off between fidelity and efficiency \cite{Bagnoud2004, Davis2021, Goorden2014, Bowman2017}, which becomes particularly steep when considering programmability over both phase and amplitude. Here, we show that, by combining our curvature method with optical ``de-curving'' via Fresnel propagation, it is possible to significantly improve this trade-off, increasing algorithmic efficiency at the expense of only a modest reduction in target fidelity. In Fig. \ref{fig:eff_vs_fid}(a), we plot the numerical simulation results of fidelity versus efficiency for a desired complex target pattern. We observe that for zero curvature, the efficiency gain from lowering fidelity is minimal within the evaluated fidelity range ($\mathcal{F}>99.6\%$). However, by including curvature, a tenfold increase in efficiency can be achieved by accepting an infidelity of order $\sim 10^{-3}$. The optimal curvature can be chosen based on the fidelity requirement and the target pattern. The absolute value of the efficiency for a pattern also depends on the region of interest, over which the fidelity and loss functions are optimized, with reducing the region of interest increasing the efficiency. However, the qualitative dependence of the efficiency on curvature remains the same.

We also investigated the trade-off between intensity and phase uniformity vs curvature for different fidelities in Figs.~\ref{fig:eff_vs_fid}(b-d). While the impact of the curvature is below 0.5\% on the intensity non-uniformity for all the curvatures and fidelities analyzed, the two phase non-uniformities do display a trade-off: if the infidelity is constrained to be below $5\cdot 10^{-4}$, then, as expected, the impact of curvature on both phase non-uniformities is very limited, but also the gain in efficiency is more modest. Conversely, if the infidelity is allowed to reach $5\cdot10^{-3}$, then the phase non-uniformities reach a few percent level.

Finally, we note that, in the gradient descent algorithm, there is flexibility in tailoring the weights of the loss function (see Eq.~\eqref{eq_loss}) to suit the requirements of a specific optical setup and constrain a certain metric more tightly.


\emph{Discussion and Outlook} -
In this work, we demonstrate a general experimental method applicable to any optical system requiring simultaneous phase and amplitude control using a single phase-only device. Our approach is especially useful for generating light patterns with structured phase distributions, whose back-propagated fields exhibit narrow intensity peaks at the SLM plane, resulting in poor amplitude overlap with the incident Gaussian beam. Adding curvature to the computational target spreads this field across the illuminated aperture, and Fresnel propagation removes the added curvature at the image plane. Our method is readily extendable to any phase-only device across the full visible spectrum, such as MEMS-based SLMs \cite{ammenwerth2025dynamicalspatiallightmodulation}, which promise flicker-noise reduction and faster updates compared to liquid crystal-based SLMs. At 411 nm, this approach produces an \(11\times11\) array of in-phase Gaussian beams with a predicted(measured) complex-field fidelity of 0.9998(0.983) and a diffraction efficiency of 21(19)\%, a tenfold increase compared to the case with no curvature. We note that, in the case of an array with random phases, the field at the modulator is already spread out, and thus there is limited efficiency gain from adding curvature.

This approach has several applications in the field of atom-based quantum computing, metrology, and simulation. In a trapped-ion crystal, overlapping an array of \(\mathrm{TEM}_{01}\) beams with a common frequency-offset field could generate oscillating spin-dependent forces along the direction orthogonal to the propagation direction of the light. This enables the use of axial modes of motion, which have wider dispersion and therefore are less affected by mode crowding with respect to the commonly used radial modes \cite{Cui2025, Mai2025, faorlin2026entanglingionsengineeredlight}. The method realized here could be used to generate parallel gates on multiple ion pairs using orthogonal branches of normal modes \cite{Zhu2023Pairwise}.

In quantum simulation of spin models, where the off-resonant spin-dependent force generates Ising-like Hamiltonians of the type $H\sim J_{ij}\sigma^\alpha_i \sigma^\alpha_j$ \cite{pagano2025varenna} with $\alpha=x,y,z$, the control over the optical phase provides an additional knob to control the structure of the spin-spin interaction, as it depends on the difference between the two optical phases $J_{ij}\rightarrow J_{ij} \cos(\phi_i-\phi_j)$, where $\phi_i$ is the optical phase on the $i$-th ion \cite{Lu2025implementing, pagano2025varenna}. Our approach could also be used for metrological purposes: for example, in a Ramsey interrogation of a tweezer array with clock transition beams individually programmed in phase and amplitude, a final pulse with distinct individual phases on subsets of atoms could read out multiple slopes of the Ramsey fringes in a single interrogation \cite{Shaw2024multi}. Simultaneous amplitude and phase control is also particularly relevant for dynamically reconfigurable optical tweezer arrays, where amplitude control ensures uniform trap depths, while phase continuity between successive holograms suppresses transient intensity fluctuations during parallel atom rearrangement \cite{Hoare2026} and helps preserve qubit coherence during three-dimensional transport \cite{duan2026threedimensionalcoherenttransportneutralatom}.

Finally, we note that scaling up this method to coherently address larger processors requires increasing the field of view while preserving the beam waist and intersite spacing. Given the curvature applied, a spot in the image plane at radius $R$ is located in the thin lens approximation at $u=(d-f)R/f$ in the SLM plane. Therefore, the distance $d$ and the corresponding curvature need to be optimized depending on the desired beam array size. For example, numerical simulations show that using our setup with an optimized $d=330$ mm, it is possible to generate a \(100\times100\) beam array with a pitch and waist similar to the $33\times33$ array, with complex-field fidelities above 99.8\% and approximately 16\% of the incident power in the signal region for both uniform and alternating site phases. Therefore, the generation of $10^4$ spots using the method presented here could be achieved using commercially available phase modulators.


\begin{acknowledgments}
The authors acknowledge Lucius Zhang and Bokai Xie for early contributions to this project. GP acknowledges that this material is based upon work supported by the U.S. Department of Energy, Office of Science, Office of Nuclear Physics, under the Early Career Award No. DE-SC0023806. GP also acknowledges the support of the Welch Foundation Award C-2154, the NSF CAREER Award (grant no. PHY-2144910), the
NSF NRT Award (grant no. 2346014), and the Office of Naval Research (grant No. N00014-23-1-2665).
\end{acknowledgments}

\bibliographystyle{sty}
\bibliography{SLM}

\clearpage

\appendix

\section{Test setup}
The data in Fig. \ref{fig_2Dimages} and Fig. \ref{fig_1DTEM} are taken in a different optical setup. In the SLM path, a $600\,\mu$m beam is expanded to a 3 mm beam using a beam expander consisting of $f_2=100$ mm and $f_3=500$ mm lenses. The expanded beam is reflected by the SLM, which is placed 50 mm from the $f_3=500$ mm lens, then traces back along the same path and passes through the final Fourier lens of $f=200$ mm. In this setup, since the SLM beam retraces its path, we need to consider both the distance between the SLM-$L_3$ and the distance between $L_1-L_2$ as contributions to the quadratic curvature. We adjust the spacing between $L_1$ and the $L_2$ lens to correct the quadratic phase curvature on the image plane and retrieve the desired electric field target $E_t(x,y)$.

\begin{figure}[htbp]
    \centering
    \includegraphics[width=0.9\columnwidth]{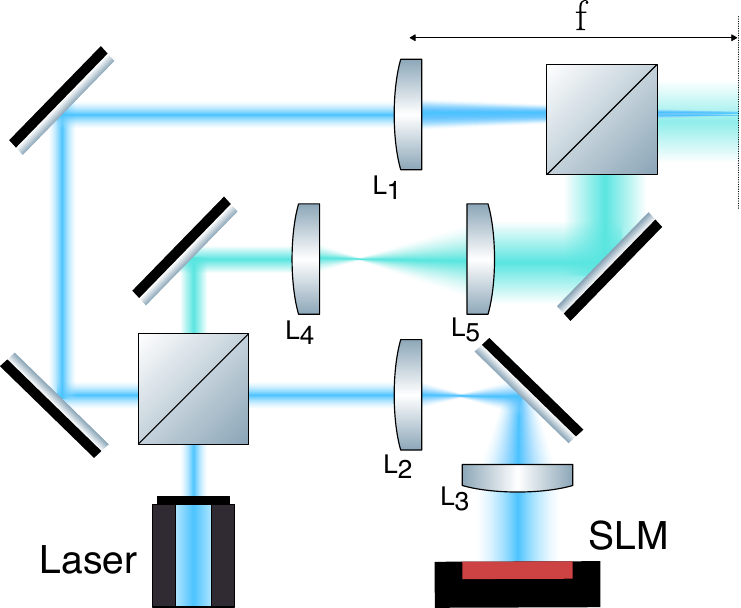}
    \caption{Optical setup used for the data in Fig.~\ref{fig_2Dimages} and Fig.\ref{fig_1DTEM}. The input beam is split into a reference beam (green) and SLM beam (blue) using a non-polarizing beam splitter, recombined after reflection from the SLM and interfered at the camera.}
    \label{fig_test_setup}
\end{figure}

\section{Optimization for different target pattern}
Here, we extend and generalize the study conducted in Fig.~\ref{fig:eff_vs_fid} and we investigate how fidelity, diffraction efficiency, and beam non-uniformity depend on the quadratic phase curvature for various structured beam patterns.

\begin{figure}[htbp]
    \centering
    \includegraphics[width=0.9\columnwidth]{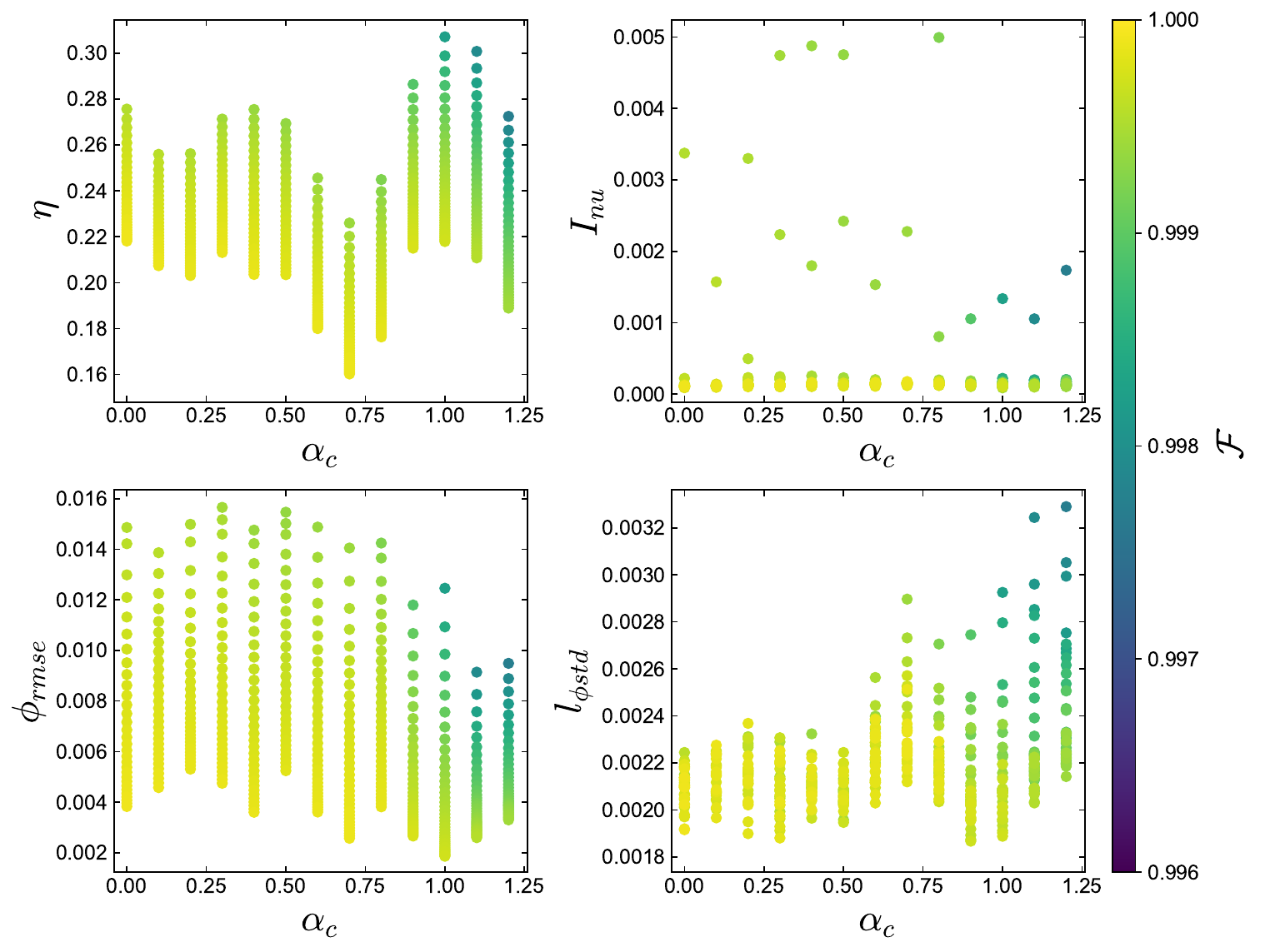}
    \caption{Efficiency and non-uniformity metrics for an 11 $\times$ 11 TEM$_{00}$ beams with random phase across the array.}
    \label{fig:11by11random}
\end{figure}

\begin{figure}[htbp]
    \centering
    \includegraphics[width=0.9\columnwidth]{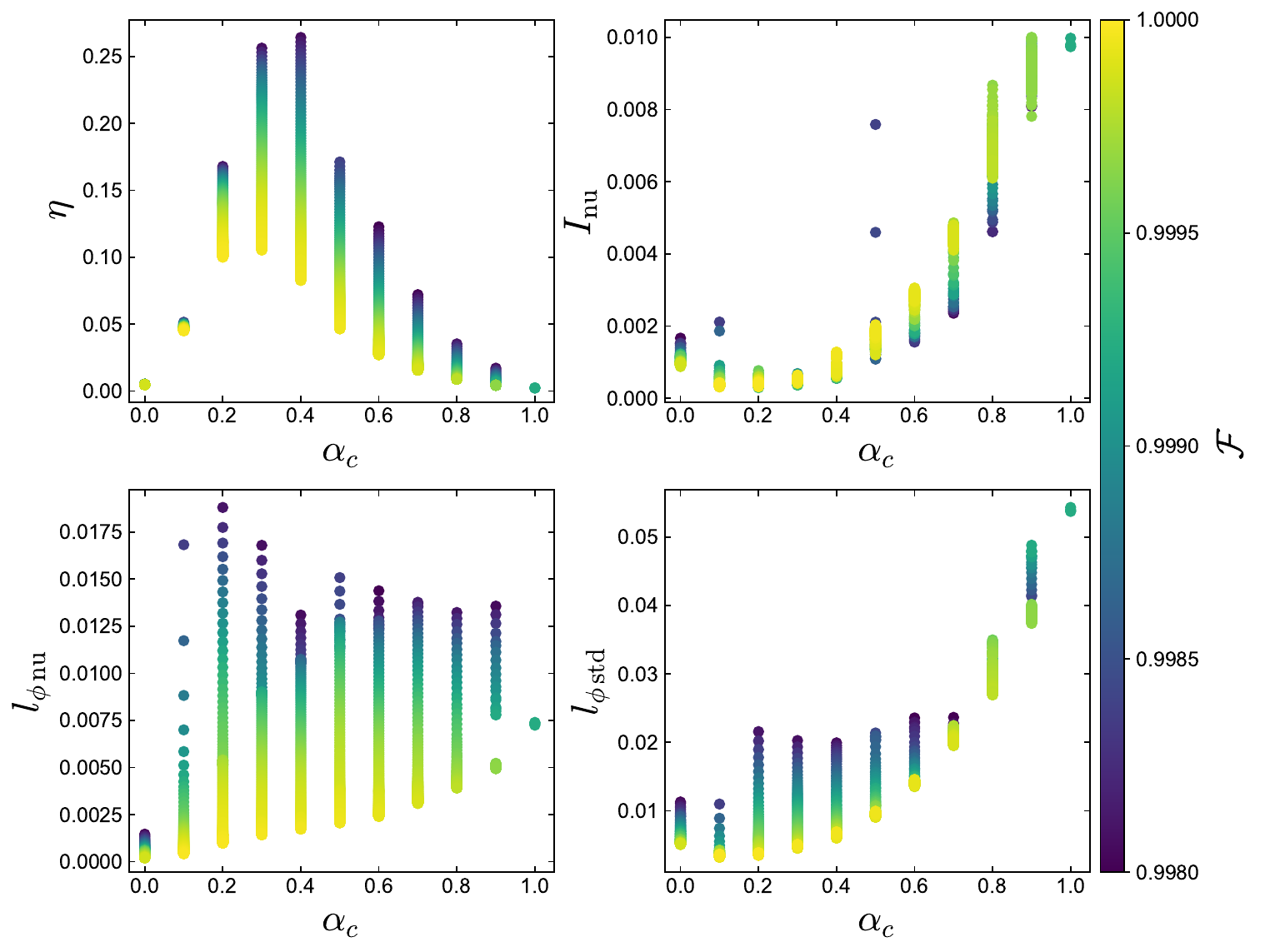}

    \caption{Efficiency and non-uniformity metrics for 33 $\times$ 33 TEM$_{00}$ beams with unifrom phase across the array.}
    \label{fig:33by33uniform}
\end{figure}

\begin{figure}[htbp]
    \centering
    \includegraphics[width=0.9\columnwidth]{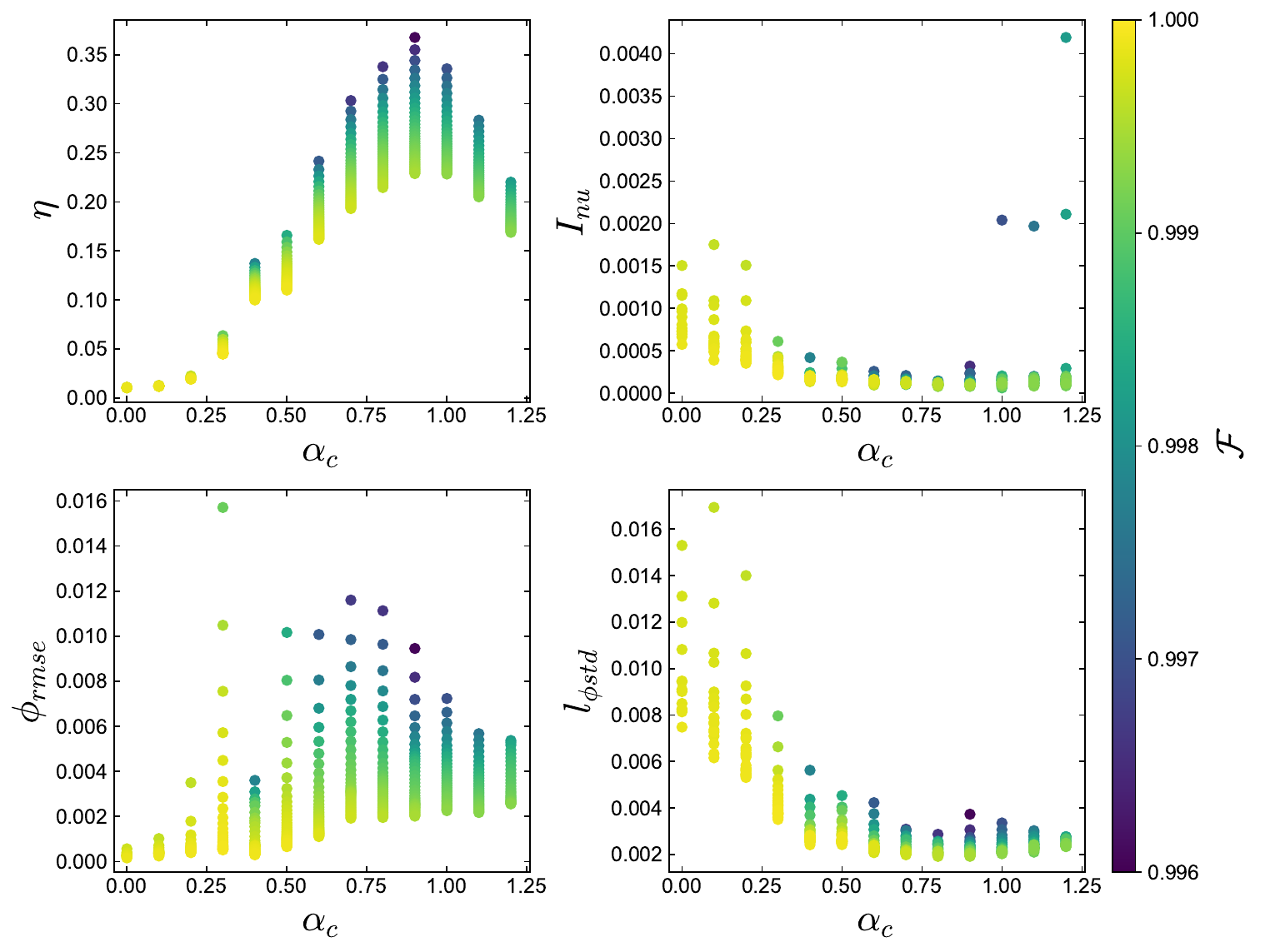}
    \caption{Efficiency and non-uniformity metrics for 11 $\times$ 11 TEM$_{00}$ beams with alternating phase across the array.}
    \label{fig:11by11alt}
\end{figure}
The improvements in the diffraction efficiency achieved with our approach is dependent on the prescribed amplitude and phase distributions in the target plane. As shown in Fig.~\ref{fig:11by11alt}, even increasing the phase gradient among neighboring beams to the maximum allowed (a $\pi$-shift), therefore creating an alternating phase pattern, produces a similar dependence of the efficiency and non-uniformities on the curvature. Additionally, when the size of a beam array with uniform phase is increased, we note a sharper dependence on the curvature, and that the optimal curvature shifts closer to zero (see Fig.\ref{fig:33by33uniform}). Conversely, for arrays with randomized phase, the optical $F(u,v)$ at the SLM plane is already spread across the Fourier plane, and there is essentially no dependence of the efficiency and non-uniformities on the applied curvature (see Fig.~\ref{fig:11by11random}).

 
\end{document}